\documentclass[aps,pra,reprint,longbibliography,floatfix,nofootinbib]{revtex4-2}
\usepackage{amsmath,amssymb,graphicx}
\newif\ifSSBMfigures
\SSBMfigurestrue
\newcommand{\SSBMfigure}[3]{%
  \ifSSBMfigures
    \includegraphics[width=#1]{#3}%
  \else
    \begingroup\setlength{\fboxsep}{0pt}%
    \fbox{\rule{0pt}{#2}\rule{\dimexpr#1-2\fboxrule\relax}{0pt}}%
    \endgroup
  \fi}

\begin{document}
\title{Restoration of Symmetry Due to Many-Body Effects in SSBM}
\author{Toshiya Sato}
\email{tshy.sato@ntt.com}
\affiliation{NTT Device Technology Laboratories, NTT Inc., 3-1, Morinosato Wakamiya, Atsugi-shi, Kanagawa 243-0198, Japan}
\begin{abstract}
In the Spontaneous Symmetry Breaking Machine (SSBM), a dissipative optical discrete-time system, weak-noise simulations reveal the return toward the symmetric state after spontaneous symmetry breaking (SSB), even though the intrinsic double-well pseudo-potential of each element remains unchanged. We investigate whether this phenomenon originates in many-body effects. For reciprocal all-to-all $\pm J$ couplings, we analyze the decay of collective perturbations and, separately, the nonlinear return of symmetry-broken states to the symmetric configuration. The fraction of random coupling patterns admitting both recovery and strict local stability rises markedly over the system sizes examined. Together with the results for a controlled family of couplings, these findings strongly support the interpretation that symmetry restoration arises from collective dynamics mediated by pseudo-spin interactions. Stability analysis and nonlinear simulations establish that restoration can occur in a model of a dissipative optical system comprising only 17 elements, suggesting a route toward experimental studies of collective effects on symmetry.
\end{abstract}
\maketitle

The breaking, emergence, and restoration of symmetry are central to understanding collective phenomena, from ordering and phase transitions to the effective laws governing many-body systems. In quantum many-body physics, symmetry restoration in scaling limits and emergent symmetries at quantum critical points have been investigated~\cite{Konik2002,Liu2024}. These studies motivated us to ask whether the unexpected restoration of symmetry in the Spontaneous Symmetry Breaking Machine (SSBM) likewise originates in collective effects, without presupposing a common mechanism with quantum systems. The SSBM was developed as a combinatorial optimization system exploiting spontaneous symmetry breaking (SSB) in a dissipative optical system; its operating principle, proof-of-concept experiments, and numerical optimization performance have been reported previously~\cite{Sato2025,SatoGoh2025,Sato2026}. Here we turn from optimization to the physics of symmetry restoration: can interactions bring a symmetry-broken system back to the symmetric configuration while its elements retain the intrinsic double-well pseudo-potential? Can such collective effects on symmetry be investigated in a small experimental system?

Interaction-induced stabilization of an isolated unstable fixed point is known from amplitude death~\cite{Saxena2012}, signed coupled maps~\cite{GadeRangarajan2013}, and coupled bistable Duffing--Holmes elements~\cite{Rakshit2017}; collective responses of signed bistable networks have also been investigated~\cite{VazMartins2010}. These studies provide relevant dynamical context. Our question is not whether collective stabilization exists in general, but whether it accounts for the restoration observed after SSB in the SSBM. Local stability of the symmetric state is required for robust restoration, yet it cannot by itself establish return from a symmetry-broken state. We test the many-body interpretation through complementary analyses of collective perturbations, nonlinear recovery, and the prevalence of recovery across coupling patterns and system sizes.

\begin{figure}[t]
\SSBMfigure{\linewidth}{0.85in}{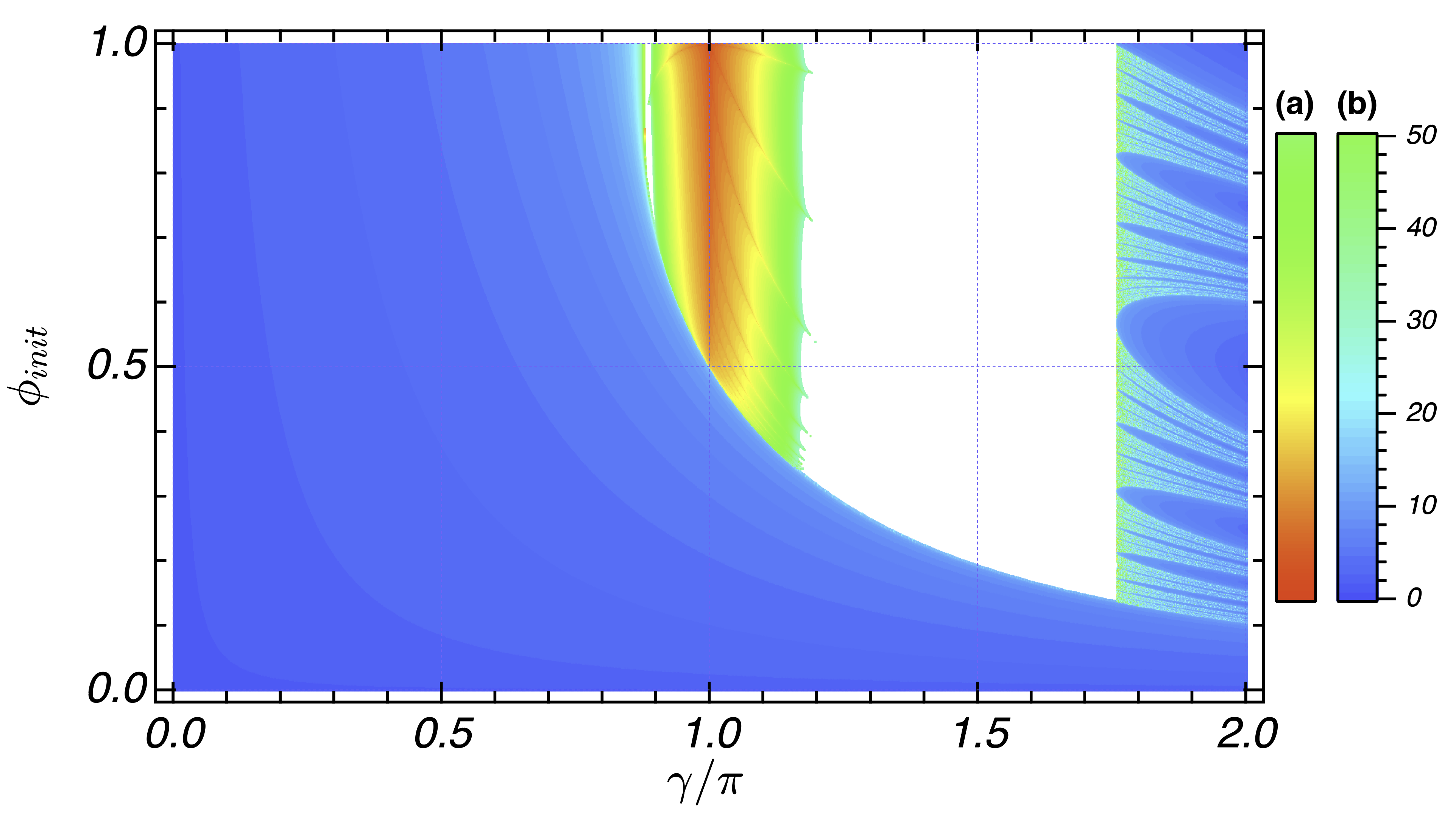}
\caption{Convergence characteristics of Eq.~\eqref{eq:fdcs} at $\theta_B=0$ as functions of initial transmittance and $\gamma/\pi$. Color scales (a) and (b) indicate the recorded iteration counts for the nonzero fixed-point and near-zero convergence criteria, respectively. Blank regions indicate grid points for which neither criterion was recorded as satisfied within its finite iteration window; they are not classified as chaotic on this basis alone.}
\label{fig:single}
\end{figure}

\begin{figure}[t]
\SSBMfigure{\linewidth}{0.85in}{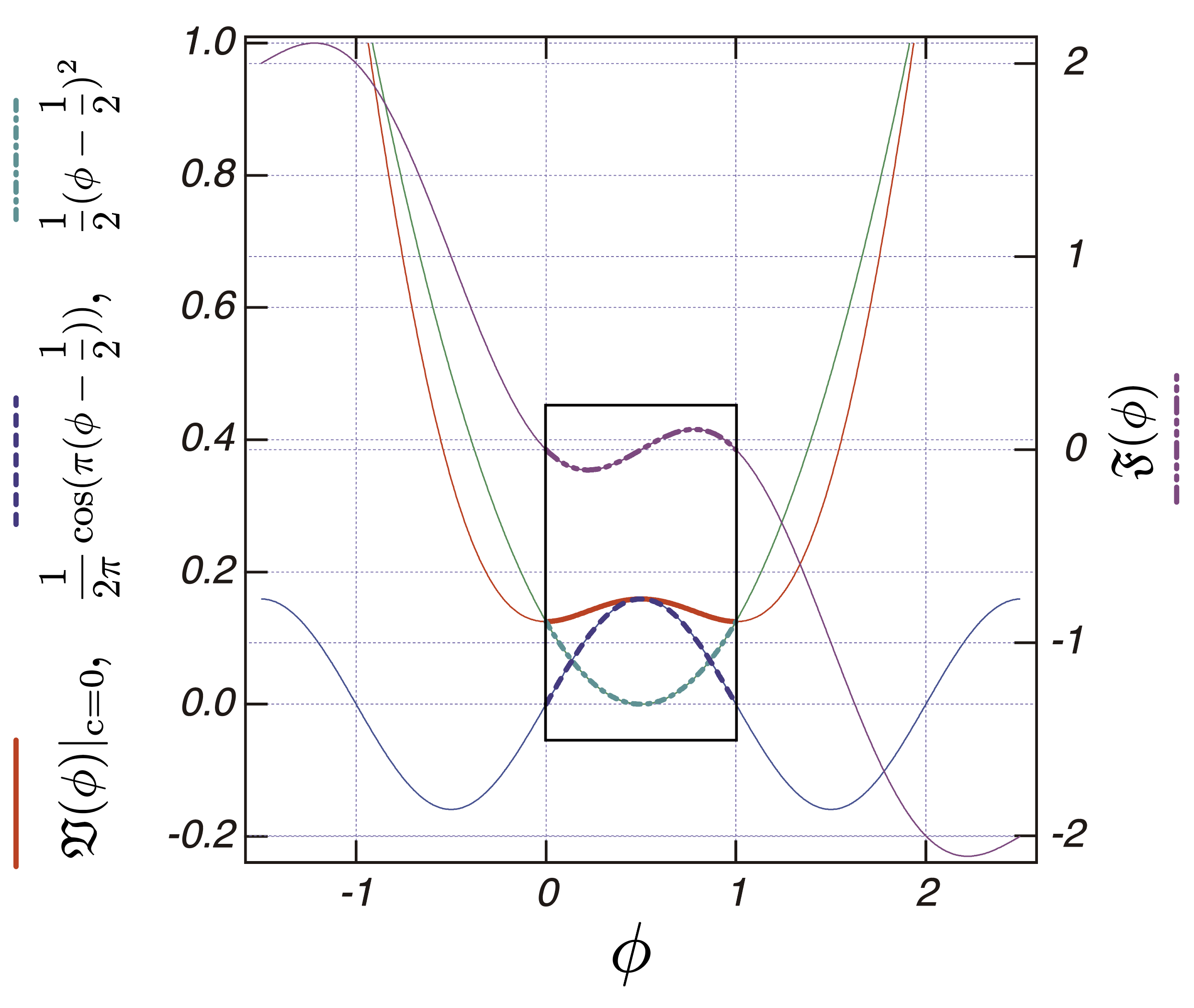}
\caption{Pseudo-force $F$ and pseudo-potential $V$ of the isolated FDCS, Eqs.~\eqref{eq:force} and \eqref{eq:potential}, at $\gamma=\pi$, $\theta_B=0$, and $c=0$. The two terms of $V$ are also plotted. Curves outside $0\le\phi\le1$ are illustrative mathematical extensions.}
\label{fig:potential}
\end{figure}

\paragraph{Intrinsic dynamics and pseudo-spin interaction.}
The SSBM is based on a full-dissipative connection system (FDCS) in which an incoming optical clock pulse is controlled by a preceding pulse. Let $\sigma_{\rm pw}$, $\Delta t$, and $\tau_{\rm pw}$ be the optical clock pulse width, repetition period, and drive-pulse width of the input Mach--Zehnder intensity modulator (MZM), respectively. Under the condition
\begin{equation}
\sigma_{\rm pw}\ll\tau_{\rm pw}\ll\Delta t,
\label{eq:pulse}
\end{equation}
the transmittance $\phi$ is governed by the iterative causality~\cite{Sato2025}
\begin{equation}
\phi_{i+m}=\sin^2\!\left(\frac{\gamma}{2}\phi_i+\theta_B\right),
\label{eq:fdcs}
\end{equation}
where $\gamma$ is the modulation efficiency and $\theta_B$ is the static phase bias. In Fig.~\ref{fig:single} we show the response to $\gamma$ at $\theta_B=0$ as a function of the initial transmittance. For $\gamma=\pi$, define $f(z)=\sin^2(\pi z/2)$. The corresponding pseudo-force is
\begin{equation}
{\mathfrak F}(\phi)=f(\phi)-\phi=\frac12\sin[\pi(\phi-\tfrac12)]-(\phi-\tfrac12),
\label{eq:force}
\end{equation}
and the pseudo-potential satisfying $-{\mathfrak V}'(\phi)={\mathfrak F}(\phi)$ is
\begin{equation}
{\mathfrak V}(\phi)=\frac{\cos[\pi(\phi-\tfrac12)]}{2\pi}
 +\frac12(\phi-\tfrac12)^2+c.
\label{eq:potential}
\end{equation}
Figures~\ref{fig:single} and \ref{fig:potential} illustrate the dynamically generated double well. At $\gamma=\pi$ the two endpoints $0$ and $1$ are stable fixed points, whereas $\phi_{\rm ufp}=1/2$ is unstable ($f'(1/2)=\pi/2>1$). The scalar potential describes the intrinsic map, not the potential of the coupled network. The external control pulses employed in the SSBM can temporarily set an element to $\phi_{\rm ufp}$ without modifying this intrinsic pseudo-potential~\cite{Sato2025}. In contrast, here we examine restoration arising from the autonomous coupled dynamics at fixed target coupling after SSB. We keep $\gamma=\pi$ and $\theta_B=0$, rather than reversing a bifurcation of the isolated-element potential by tuning those parameters.


To describe the coupled SSBM, let $\boldsymbol{\Phi}(t)=(\phi_1(t),\ldots,\phi_N(t))^{\mathsf T}$ and $\overline{\boldsymbol{\Phi}}=\mathbf1-\boldsymbol{\Phi}$. In the notation of the pSI update~\cite{SatoGoh2025}, all elements are updated synchronously according to
\begin{equation}
\phi_i(t+1)=\mathcal N(n,\pi,C_i),
\label{eq:map}
\end{equation}
\begin{equation}
\mathcal N(n,\pi,z)=f^{\circ n}(z),
\label{eq:nested}
\end{equation}
where $f^{\circ n}$ denotes $n$ compositions of $f$. The complementary branch in the interaction transformation is made explicit as
\begin{equation}
\begin{split}
C_i=\frac12\big[&f\!\left(\left|\sqrt{\phi_i}+{\mathcal Q}_i(\boldsymbol{\Phi})\right|^2\right)\\
 &+1-f\!\left(\left|\sqrt{1-\phi_i}+{\mathcal Q}_i(\overline{\boldsymbol{\Phi}})\right|^2\right)\big].
\end{split}
\label{eq:complement}
\end{equation}
Here
\begin{align}
 {\mathcal Q}_i&={\mathcal Q}_i^{\rm FM}+{\mathcal Q}_i^{\rm AFM},\label{eq:qsum}\\
 {\mathcal Q}_i^{\rm FM}&=-\sum_{j\ne i} {\mathcal J}_{ij}^{\rm FM}(\sqrt{\phi_i}-\sqrt{\phi_j}),\label{eq:qfm}\\
 {\mathcal Q}_i^{\rm AFM}&=-\sum_{j\ne i} {\mathcal J}_{ij}^{\rm AFM}(\sqrt{\phi_i}-\sqrt{1-\phi_j}),\label{eq:qafm}\\
 {\mathcal J}_{ij}^{\rm FM}&=\begin{cases}g&S_{ij}=+1,\\0&S_{ij}=-1,\end{cases}\label{eq:jfm}\\
 {\mathcal J}_{ij}^{\rm AFM}&=\begin{cases}0&S_{ij}=+1,\\g&S_{ij}=-1.\end{cases}\label{eq:jafm}
\end{align}
The matrix $S$ represents the signs of the FM and AFM interactions (signed adjacency matrix) and satisfies $S_{ii}=0$ and $S_{ij}=S_{ji}=\pm1$ ($i\ne j$). We take the Sherrington--Kirkpatrick (SK) model~\cite{SK1975} as a structural reference and use its reciprocal all-to-all connectivity with binary coupling signs. The SSBM is a discrete dynamical system, not the equilibrium SK Hamiltonian. In particular, the absolute coupling magnitude $g$ is normalized as
\begin{equation}
 g=\frac{{\mathcal J}^*}{N-1}.
\label{eq:normalization}
\end{equation}
For $0\le {\mathcal J}^*\le1$, the input amplitude $\sqrt{\phi_i}+{\mathcal Q}_i$ is a convex combination of the appropriate square-root transmittances, ensuring the amplitude bound for every state (also for the complementary branch). Results beyond ${\mathcal J}^*=1$ are shown only as continuations of the mathematical map; the physical bound is not generally guaranteed there. The number of nested layers is fixed at $n=1$ throughout this work. At zero coupling the full update of Eqs.~\eqref{eq:map}--\eqref{eq:complement} is $f\circ f$, whose center is likewise unstable. The pSI vanishes when every element equals $1/2$, so the fixed-point location is unchanged. Yet a small displacement from this state generally produces a nonzero interaction response. This response provides a possible collective mechanism for the observed symmetry restoration.

\begin{figure}[t]
\SSBMfigure{\linewidth}{0.85in}{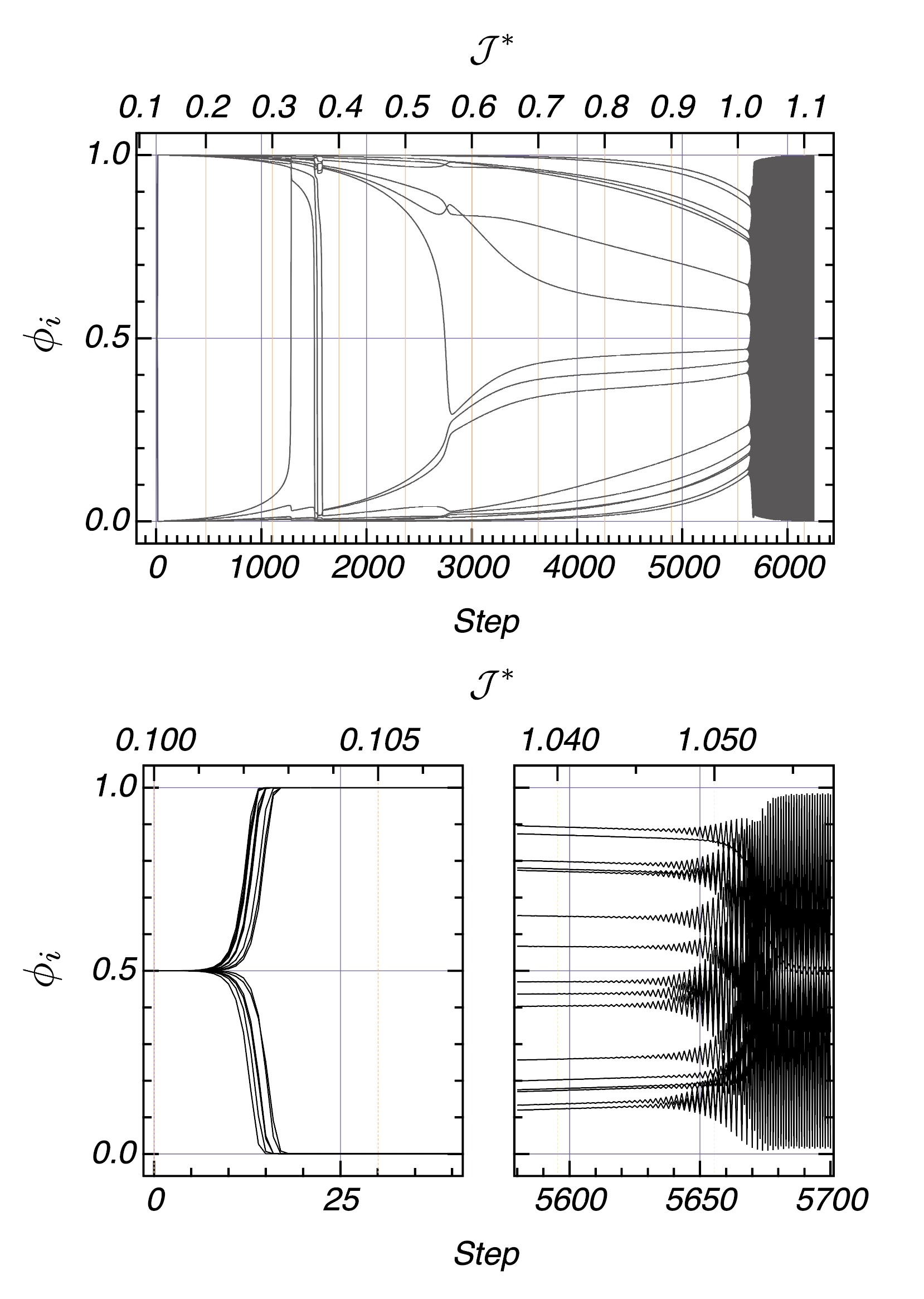}
\caption{Representative noisy trajectories of the reciprocal $N=16$ system with ${\mathcal J}^*$ increased linearly from 0.1 to 1.15 over 6250 updates. (a) Full evolution, (b) initial steps, (c) enlarged view of the onset of reversing motion. Values beyond 1 are outside the generally guaranteed amplitude domain.}
\label{fig:ramps16}
\end{figure}

\begin{figure}[t]
\SSBMfigure{\linewidth}{0.85in}{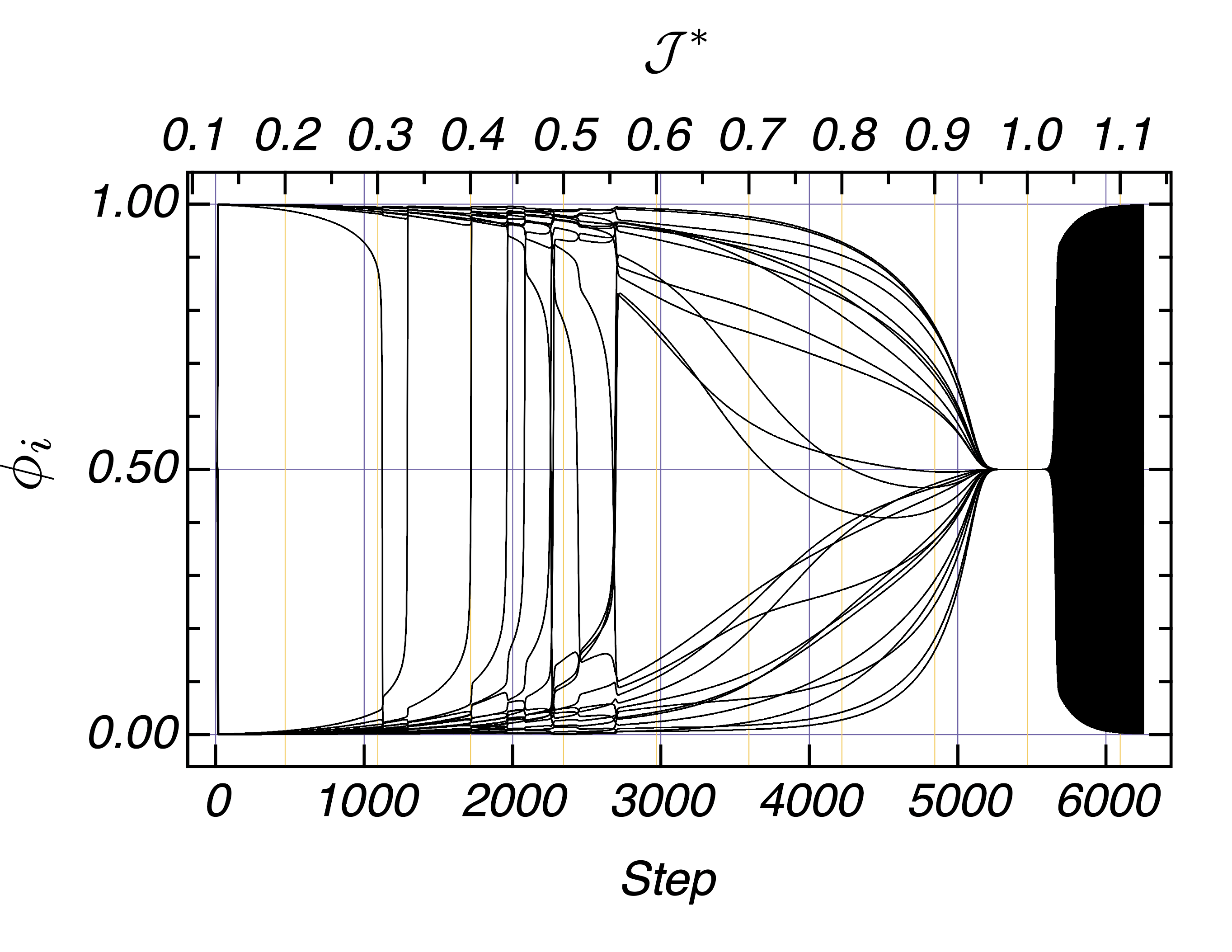}
\caption{Representative noisy trajectories of the reciprocal $N=25$ system under the same ramp protocol as Fig.~\ref{fig:ramps16}. The coupling matrix is shared with Fig.~\ref{fig:fixed25}. The range ${\mathcal J}^*>1$ is a mathematical extension.}
\label{fig:ramps25}
\end{figure}

\begin{figure}[t]
\SSBMfigure{0.92\linewidth}{0.85in}{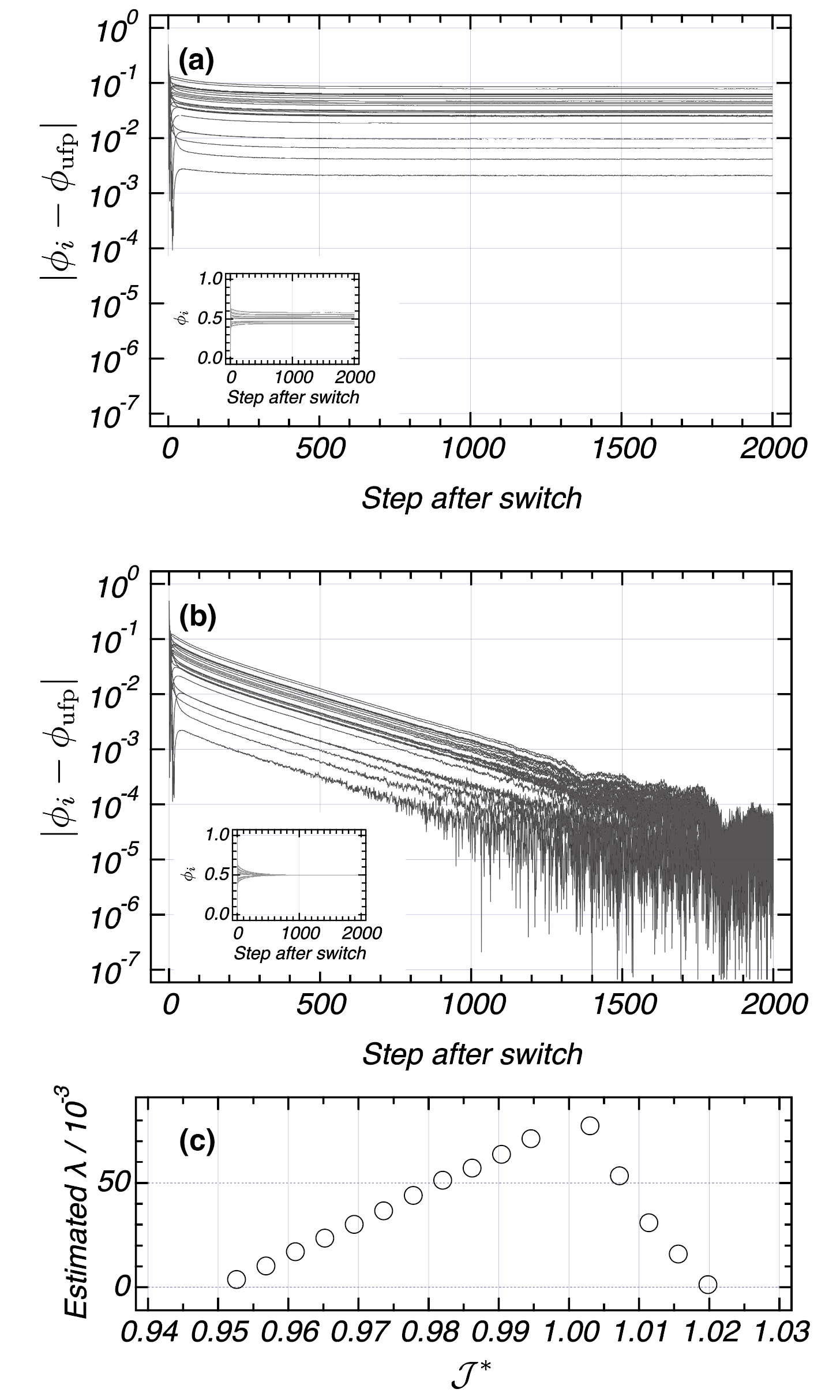}
\caption{Fixed-coupling trajectories with weak noise for the reciprocal $N=25$ matrix. After 500 uncoupled updates, (a) ${\mathcal J}^*=0.9484$ and (b) 0.9526 are applied for 2000 updates from the same prepared state. Semilogarithmic plots of individual absolute center distances; insets show $\phi_i$. (c) Estimated exponential decay rate of the collective displacement for one trial at each coupling strength.}
\label{fig:fixed25}
\end{figure}

\paragraph{Observation and definition of symmetry restoration.}
At weak coupling the elements are attracted toward the SSB endpoints. As ${\mathcal J}^*$ increases, the pSI competes with this attraction and shifts the trajectories away from the endpoints. Figures~\ref{fig:ramps16} and \ref{fig:ramps25} illustrate the evolution at $N=16$ and $25$ for representative reciprocal sign matrices, with ${\mathcal J}^*$ ramped from 0.1 to 1.15. All elements start at $\phi_i=1/2$; weak Gaussian noise is introduced at every update to model a physical implementation (Sec.~S1~\cite{SM}).\footnote{No artificial clipping is applied; the nonlinear transfer characteristic of the MZM is retained, including for inputs outside the nominal interval.} The noise seeds SSB, and the subsequent behavior depends on the coupling matrix and history. In Fig.~\ref{fig:ramps16}, the elements leave the wells but do not collectively approach the center before sign-reversing motion sets in. In contrast, Fig.~\ref{fig:ramps25} exhibits an intermediate regime in which all elements approach the center before reversing motion. This return toward the isolated unstable fixed-point value, despite the unchanged double well, motivated the present investigation. Individual reversing trajectories are resolved in Sec.~S1. To distinguish this approach from a time average of oscillations, we prepare an SSB state at ${\mathcal J}^*=0$ for 500 steps and switch instantaneously to a fixed target coupling. The same reciprocal $N=25$ sign matrix is used in Figs.~\ref{fig:ramps25} and \ref{fig:fixed25}. At ${\mathcal J}^*=0.9484$, the elements remain displaced from $\phi_{\rm ufp}$; at ${\mathcal J}^*=0.9526$, all approach it, with residual noise-induced fluctuations. We define symmetry restoration as the merging of all pseudo-spin asymptotic points onto the isolated unstable fixed-point value in the ideal dynamics; the noisy trajectories demonstrate the corresponding near-central state. Here instability refers to the intrinsic dynamics of the uncoupled element. The deterministic update $G$ satisfies $G(\mathbf1-\boldsymbol{\Phi})=\mathbf1-G(\boldsymbol{\Phi})$ by the complementary branches and $f(1-z)=1-f(z)$; symmetric noise preserves this symmetry in distribution. Inversion reverses every displacement $\phi_i-\phi_{\rm ufp}$. It is the selected state, not the symmetry of the evolution law, that changes from broken to restored. Neither zero mean polarization nor an oscillatory time average establishes restoration.


Before noise-induced fluctuations dominate, the displacement decreases approximately exponentially. We estimate the exponential decay rate $\lambda$ from the negative slope of $\ln R(t)$, where $R(t)=[N^{-1}\sum_i(\phi_i(t)-1/2)^2]^{1/2}$ is the rms displacement of the pseudo-spins. Figure~\ref{fig:fixed25}(c) shows the result of one trial at each of 16 coupling strengths. The rate rises toward ${\mathcal J}^*\simeq1$ and then falls, suggesting a connection with the reversing dynamics at stronger coupling. This preliminary observation motivates further tests of the collective mechanism.

\paragraph{Collective dynamics underlying symmetry restoration.}
We first restrict the coupling matrices to signed complete graphs $\Sigma_N$~\cite{Zaslavsky2010} with negative subgraph $\Sigma_N^-=C_N^m$, where $N=4m+1$ and $C_N^m$ is the $m$th power of the cycle~\cite{Lin2011}. Distinct vertices are coupled antiferromagnetically if their cyclic distance is at most $m$, and ferromagnetically otherwise. We call these cycle-power signed complete graphs. Each vertex has the same number $(N-1)/2$ of positive and negative edges, so this family supplies a controlled size comparison. For each of $N=5,9,13,17,21,25$, one labeled coupling pattern within this family was drawn for the preliminary ramp study (Sec.~S2, Figs.~S2 and S3 of the Supplemental Material~\cite{SM}). The preliminary recovery observed for the larger sizes motivates a fixed-coupling test of the proposed collective mechanism in the same family.

As a first test of the proposed mechanism, we ask whether interactions can suppress the intrinsic instability by considering small displacements of the elements from the coupled state $\boldsymbol{\Phi}_{\rm s}=\phi_{\rm ufp}\mathbf1$, in which every element takes its isolated unstable fixed-point value. We call this the fully symmetric unstable fixed point, with ``unstable'' referring specifically to the intrinsic dynamics at zero coupling. Local stabilization is necessary for robust restoration but insufficient to establish that SSB states can return to this point. Through the pSI, the displacement of each element is coupled to the displacements of its neighbors while the intrinsic double-well pseudo-potential is retained. The matrix governing their one-step linear evolution (Jacobian) for $n=1$ is (Sec.~S3~\cite{SM})
\begin{equation}
 A({\mathcal J}^*)=\frac{\pi^2}{4}\left[(1-{\mathcal J}^*)I+\frac{{\mathcal J}^*}{N-1}S\right].
\label{eq:jacobian}
\end{equation}
Each eigenvalue of $A$ gives the signed one-step amplification factor of a collective perturbation mode. If the largest magnitude (spectral radius) satisfies $\rho(A)<1$, all modes decay exponentially: the fully symmetric unstable fixed point is then locally exponentially (and hence asymptotically) stable in the coupled dynamics~\cite{Elaydi2005}. Equation~\eqref{eq:jacobian} expresses the competition between intrinsic amplification and interaction-induced mixing, related to coupled-map stabilization and signed-Laplacian analyses~\cite{GadeRangarajan2013,Altafini2013}. At zero coupling, $\rho=\pi^2/4>1$. Interactions can suppress every mode without altering the intrinsic pseudo-potential. The uniform displacement mode is size independent for the prescribed family, but modes with different displacements across elements depend on $N$. No range of coupling damps all modes at $N=5,9$; such ranges exist and broaden for $N=13,17,21,25$ (Fig.~S4).

For the matrix of Figs.~\ref{fig:ramps25} and \ref{fig:fixed25}, the extreme eigenvalues of $S$ (Sec.~S8) give $0.950155792<{\mathcal J}^*<1.020184709$ for strict stability of the mathematical map. To establish that recovery does not require continuing noise, independent noise-free simulations with this matrix use 128 separately prepared SSB states. Nonrecovery at 0.9484 and recovery at 0.9526 are confirmed (0/128 and 128/128, respectively); at 0.9526 the fitted decay rate $0.00378187$ per update agrees with $-\ln\rho=0.00378193$. The maximum of the theoretical decay rate at ${\mathcal J}^*\simeq0.998306$ corresponds to a change from a sign-preserving to a sign-reversing dominant mode (Sec.~S8). A more detailed evaluation of the noisy ensemble, including four extra coupling strengths near the maximum, corroborates the trend in Fig.~\ref{fig:fixed25}(c) (Secs.~S1 and S8, Fig.~S13); the conditional median decay rates differ from the ideal prediction by less than 0.9\% at all 20 tested strengths. The single-trial estimates in Fig.~\ref{fig:fixed25}(c) need not equal the asymptotic rate.

Decay of small perturbations does not by itself show whether elements that have already reached the wells can return to the center~\cite{Rakshit2017,Menck2013}. In separate noise-free statistical calculations, we prepare symmetry-broken states by evolving small random perturbations of the symmetric state for 500 steps at ${\mathcal J}^*=0.001$, then switch to a fixed target coupling. We examine 1000 initial configurations per sampled coupling in $[0.80,1.00]$, including additional points near the narrow stability intervals (Sec.~S4~\cite{SM}). The finite-time restoration fraction $P_{\rm conv}$ is the fraction for which every element stays within $10^{-2}$ of $\phi_{\rm ufp}$ throughout the final 100 updates of a 2500-step observation. A separate joint indicator requires $\rho(A)<1$ as well. At each of $N=13,17,21,25$ there are sampled couplings with full recovery and strict stability. Exceptional terminal successes in unstable systems must not be interpreted as robust stability against arbitrary perturbations~\cite{Pecora1997,Jost2002}. Conversely, starting near the center (Sec.~S5~\cite{SM}) lets us examine how coupling suppresses the perturbations responsible for SSB and how stronger coupling leads to reversing motion. These two initial-value tests, together with the all-mode analysis, support collective stabilization as the dynamical mechanism underlying the observed restoration.

\paragraph{Statistical tests without a prescribed graph structure.}
To test whether the observed restoration is a collective phenomenon beyond the controlled family, we investigate reciprocal all-to-all binary sign matrices drawn with no structural constraint beyond reciprocity, no self-coupling, and equal absolute magnitudes. The 1024 possible labeled matrices at $N=5$ are enumerated exactly; for each larger size we sample 1000 distinct matrices (Sec.~S6~\cite{SM}). The number of matrices exhibiting strict stability somewhere in the interval $[0.80,1.00]$ is distinguished from the number for which numerical restoration is also observed. We define a joint success if a tested SSB state meets the terminal criterion at a tested $J^*$ and the entire spectrum is strictly stable. We count a coupling pattern once if at least one tested coupling and initial state meets both conditions, then divide by the number of patterns. This measures how often a pattern permits robust restoration within the tested range, rather than the largest fraction at a single coupling or an average over initial states for one fixed pattern. Section S6 reports the sampling and Wilson confidence intervals; these intervals quantify finite matrix-sampling uncertainty, not variation across all possible SSB initial states. The author used ChatGPT to assist in preparing and reviewing numerical-analysis code and statistical summaries, as described in the AI Use Disclosure. The numerical protocols and consistency checks are specified in the Supplemental Material.

\begin{figure}[t]
\SSBMfigure{\linewidth}{0.85in}{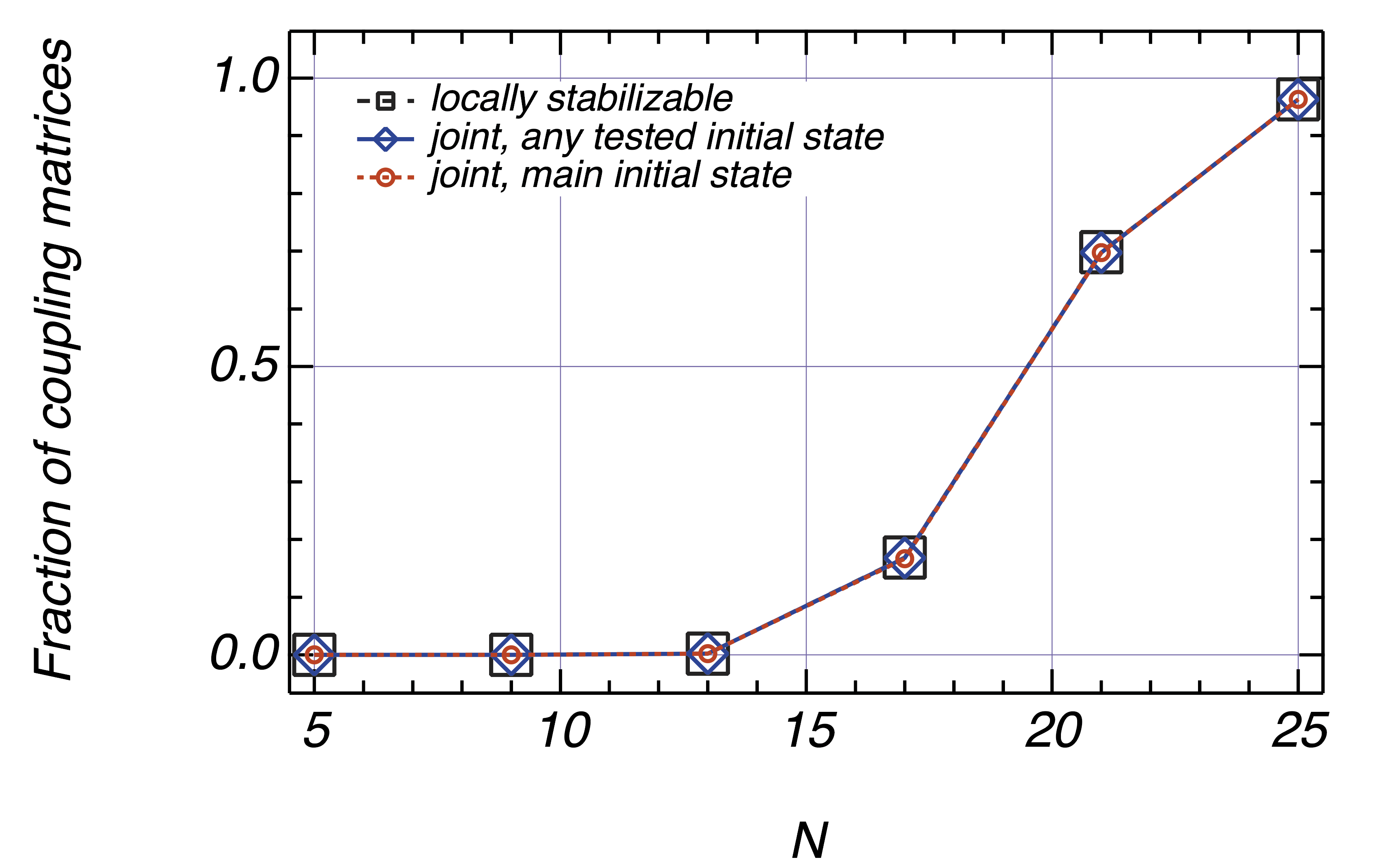}
\caption{Size dependence of the interval fraction over reciprocal sign matrices for ${\mathcal J}^*\in[0.80,1.00]$. Open squares: fraction with a nonempty strict stability interval. Circles: joint numerical restoration and strict stability for at least one tested initial condition; crosses: using the main initial state for $N\ge9$ (all signs at $N=5$, which gives zero joint successes). Error bars are not plotted to avoid obscuring the nearby series. Wilson 95\% confidence intervals for the sampled any-state joint fractions are reported in Sec.~S6 of the Supplemental Material; the $N=5$ result follows exact enumeration. The finite-time-only comparison is also given there.}
\label{fig:ensemble}
\end{figure}

Figure~\ref{fig:ensemble} shows that the joint interval fraction increases markedly with system size: from zero successes at $N=5$ and 9 to $0.168$ at $N=17$ and $0.963$ at $N=25$ (including additional initial-state tests). The absence of strict stability at $N=5$ is established by full enumeration and analytically (Sec.~S6); zero successes in a finite random sample at $N=9$ do not exclude rare patterns. The close correspondence between the fractions for stabilization and recovery indicates that many stabilized states are accessible from the tested SSB states. Restoration is not restricted to the cycle-power structure and becomes common among random patterns at the larger sizes examined. By Eq.~\eqref{eq:normalization}, the total absolute coupling input per element is $(N-1)g={\mathcal J}^*$, independent of $N$ at fixed ${\mathcal J}^*$. Thus the size dependence is not simply a consequence of increasing the total coupling strength. The growing prevalence of stabilization is consistent with the decreasing magnitudes of the eigenvalues of normalized random reciprocal sign matrices as $N$ grows~\cite{BaiYin1988,GadeRangarajan2013}. This does not establish that the nonlinear restoration probability tends to unity in the thermodynamic limit.

\paragraph{Conclusion.}
We investigated the physical origin of symmetry restoration after SSB in the SSBM, with the intrinsic double-well pseudo-potential unchanged. The decay of all collective perturbation modes, nonlinear recovery from symmetry-broken states, and growing prevalence of recovery in random coupling patterns provide mutually consistent evidence. Together they strongly support the interpretation that restoration arises from collective dynamics mediated by pairwise pSI, a many-body effect in this sense, without implying irreducible higher-order interactions. The evidence concerns the reciprocal model and tested initial-state protocols; it does not establish universal attraction or a thermodynamic phase transition.

The occurrence of restoration in relatively small dissipative optical systems offers a route toward experimental studies of symmetry and collective effects. The cycle-power graph with $N=17$ has eight FM and eight AFM neighbors per element, 136 reciprocal edges, and the ideal strict stability interval $0.838670<{\mathcal J}^*<0.870214$. At ${\mathcal J}^*=0.86$, the ideal model has $\rho(A)\simeq0.96268$ and all 1000 sampled SSB preparations recover (Sec.~S7). These results verify both the decay of all collective perturbation modes and nonlinear recovery after SSB in a model comprising only 17 elements. Quantum studies of emergent symmetry have examined lattices as large as $96\times96$ and $20\times20$ sites~\cite{Ma2019,Liu2024}. Although quantum criticality and the present restoration are distinct phenomena, the 17-element SSBM, with far fewer constituent elements than in these cited studies, suggests that collective effects on symmetry could be investigated experimentally in small systems while resolving individual-element dynamics. The comparison concerns the system sizes studied, not a minimum size required for either emergent symmetry or restoration in the SSBM. Further size reduction through coupling-topology optimization, modulation and coupling tolerances, noise, synchronization, and dependence on coupling schedules remain to be investigated.

A further question is whether increasing interaction strength at fixed noise corresponds quantitatively to lowering temperature, and how the evolution of the state distribution during restoration relates to entropy. A stochastic description of the SSBM and appropriate entropy measures will be developed to test these possible correspondences and clarify similarities and differences with symmetry phenomena in quantum many-body systems.

\paragraph{Data availability.}
The data supporting the findings of this study are not publicly available owing to institutional data-sharing policies. The data are available from the author upon reasonable request, subject to the applicable institutional data-sharing policies and review.\par
\paragraph{AI Use Disclosure.}
The author used ChatGPT (OpenAI, including GPT-6) to assist with preparing and reviewing numerical-analysis code, organizing simulation and statistical workflows, checking selected numerical results, preparing or reviewing Igor Pro plotting procedures, and revising scientific explanations in the manuscript. The author specified the research objectives, SSBM equations, simulation and sampling protocols, and evaluation criteria, directed the AI-assisted tasks, and assessed the computational results through the analytical and numerical comparisons reported in the Supplemental Material. All figures were created by the author in Igor Pro from the numerical datasets. The author takes responsibility for the research methods, reported results, scientific interpretations, and manuscript.\par

\bibliographystyle{apsrev4-2}
\bibliography{SSBM_refs}
\end{document}